# The action cost of information: A structural framework for quantum contextuality

Maksym Altunin

*Independent Researcher, Kyiv, Ukraine*

ABSTRACT

Quantum contextuality can be viewed as an information-capacity signature of a structural limitation on physical distinguishability. We adopt, as a working principle, a coherence threshold formulated in terms of prequantum holonomy: physically distinguishable alternatives are associated with admissible phase-space loops whose accumulated action cannot be made arbitrarily small, with the scale set by the reduced Planck constant.

To translate this principle into a quantitative state-space constraint, we introduce a capacity measure of effective distinguishability. For finite families of pure states within a single measurement context, the capacity is the dimension of their linear span; for mixed states, it is given by the exponential of the von Neumann entropy (in nats). The measure is additive within a commuting context, but becomes subadditive across incompatible contexts, with strict subadditivity whenever the corresponding Hilbert subspaces overlap. In this sense, contextuality is captured here as a subadditivity-based witness of constrained distinguishability implied by the action budget.

The framework connects the holonomy-based coherence threshold to non-additive effective state counting and relates this viewpoint to topological quantization phenomena, including flux quantization and protected modes, by interpreting them as manifestations of globally consistent phase structure under action quantization.

## 1. Introduction

### *1.1. Origin of quantum rules*

Quantum mechanics rests on fundamental principles – quantization and contextuality – that are traditionally introduced axiomatically.[1] Quantization enters through the phase factor $e^{iS/\hbar}$ and the canonical commutation relations; contextuality through no-go theorems such as Kochen–Specker [1] and their operational refinements [2–4]; and Planck’s constant appears as an empirical parameter fixing the scale of action.

A central question in quantum foundations is whether these cornerstones can be derived from structural principles rather than postulated independently. Addressing this question is essential for a physically grounded account of quantum mechanics. A structural derivation would unify seemingly disparate features of quantum theory and clarify why nature exhibits quantum behavior at fundamental scales.

Recent developments in quantum information theory suggest that information-theoretic constraints may play a fundamental role in determining the structure of quantum mechanics [5,6]. This motivates our investigation of whether contextuality and quantization can emerge from a single principle governing the relationship between action and information.

### *1.2. Structural role of the reduced Planck constant*

Geometric quantization indicates that the reduced Planck constant is required for global phase coherence. Motivated by this, we consider a universal coherence threshold: for physically admissible loops $\gamma$ relevant to distinguishability in extended phase space, the action increment

$$\delta S[\gamma] := \oint_{\gamma} \Lambda, \qquad \Lambda = p\,dq - H\,dt,$$

satisfies a minimum bound set by the reduced Planck constant, where the Poincaré–Cartan one-form encodes momentum–position and energy–time conjugate pairs.

Below this threshold, nontrivial holonomies of the prequantum connection obstruct a globally consistent phase convention compatible

*E-mail address:* wegoua@gmail.com.

[1] The uncertainty principle can be viewed as a corollary of the same structural limitation on distinguishability; we focus here on quantization and contextuality as primary targets.

[2] Section 2 introduces the formal notion of a *support*, an equivalence-class representation of a distinguishable alternative.

with distinguishability. Thus the reduced Planck constant functions as the minimal quantum of physical distinguishability.[2]

### *1.3. Aim and structure of this paper*

We investigate the information-theoretic consequences of the coherence threshold. A finite action budget implies a universal upper bound on the number of distinguishable states accessible to any system. This motivates the definition of a capacity measure: for finite families of pure states within a single context it equals the dimension of the Hilbert subspace spanned by the accessible set, while for mixed states it is defined through the von Neumann entropy [7,8]. We show that this measure is additive for mutually orthogonal families within a commuting context, but becomes subadditive across incompatible ones, with strict subadditivity when the associated subspaces overlap. In this formulation, quantum contextuality follows as a structural consequence of the action bound.

The paper is organized as follows. Section 2 develops the mathematical framework for the capacity measure. Section 3 establishes the main theorems: the informational bound implied by the finite action budget and the emergence of contextuality via strict subadditivity. Section 4 discusses physical implications, experimental signatures, and situates the framework relative to current work in quantum foundations, quantum information, and condensed matter physics. Section 5 concludes. Appendix A provides the proof of the subadditivity theorem.

### *1.4. Related contemporary work*

Empirical evidence for the structural role of the reduced Planck constant arose with the integer quantum Hall effect [9], where the quantized Hall conductance appears in units directly tied to a Chern number. Subsequent advances in topological matter, including topological insulators and photonic systems [10], reinforced the connection between quantization and topology.

In quantum foundations, contextuality is increasingly treated as a quantifiable resource. The resource-theoretic framework [5,11,12] has clarified its informational role and connection to quantum computational advantage. Operational approaches to contextuality [2–4] have provided experimentally testable criteria and connected contextuality to fundamental quantum correlations.

Furthermore, the connection between non-additive measures and quantum mechanics has been explored from an information-theoretic perspective [13], arriving at conclusions similar to ours regarding the necessity of non-additive state quantification in quantum theory. Our framework grounds contextuality in the bounded availability of action quanta, while connecting to the resource-theoretic and information-theoretic perspectives through the capacity measure.

## 2. Capacity framework: Definitions and basic principles

### *2.1. Fundamental principle: The coherence threshold*

We introduce a structural framework based on an *action cost of distinguishability*. The starting point is the *coherence threshold*: any physically distinguishable alternative (represented below by a *support*) requires a nonzero increment of action, quantified by the Poincaré–Cartan one-form on extended phase space. Throughout, we take the reduced Planck constant $\hbar = h/(2\pi)$ (SI unit: J·s) as the universal quantum of action that fixes the minimal distinguishability scale.

Concretely, for an admissible closed loop $\gamma$ in extended phase space we define the action increment

$$\delta S[\gamma] := \oint_{\gamma} \Lambda, \qquad \Lambda := p\,dq - H\,dt, \tag{2.1}$$

and impose the threshold condition that physically distinct alternatives correspond to loops whose associated prequantum holonomy is nontrivial. A support that realizes the minimal nontrivial holonomy class in the chosen normalization is termed a *minimal support*.

In this work we do not attempt to derive the threshold itself. Rather, we develop its information-theoretic consequences and show how a finite action budget leads to universal bounds on effective distinguishability.

### *2.2. Mathematical framework*

*Notation.* We adopt the following conventions:

- $q, p$: canonical coordinate and momentum on phase space; $t$: time coordinate; $H$: Hamiltonian (energy)
- $\Lambda$: Poincaré–Cartan one-form on extended phase space (units: action), $\Lambda = p\,dq - H\,dt$
- $\omega$: canonical symplectic two-form on phase space, $\omega = dp \wedge dq$
- $\gamma$: a closed loop in extended phase space; $\Sigma$: a capping surface with $\partial\Sigma = \gamma$
- $\hbar = h/(2\pi)$: reduced Planck constant (quantum of action); $h = 2\pi\hbar$
- $S_*$: convention-dependent minimal distinguishability threshold (set to $S_* = \hbar$ in this work as a bookkeeping convention)
- $\Psi(x)$: a local section (trivialization) of the prequantum line bundle, written in polar form $\Psi = \rho e^{i\Theta}$
- $\rho, \Theta$: amplitude and phase, with $\rho \geq 0$ and $\Theta \in S^1$
- $\mu_{\Omega}$: capacity measure (effective number of distinguishable states)
- $S_{\mathrm{vN}}(\rho) := -\mathrm{Tr}(\rho \ln \rho)$: von Neumann entropy
- CSCO: complete set of commuting observables; $\mathcal{H}$: Hilbert space

The basic object of the framework is a phase field written in polar form,

$$\Psi(x) = \rho(x)\, e^{i\Theta(x)}, \qquad \rho(x) \geq 0, \;\; \Theta(x) \in S^1. \tag{2.2}$$

*Action one-form and holonomy.* The geometric quantity associated with the phase is the Poincaré–Cartan one-form $\Lambda$ in (2.1). In geometric quantization, the prequantum connection is locally represented (in a trivialization) by $\Lambda/\hbar$; its holonomy around a loop $\gamma$ is encoded by the phase factor

$$\mathrm{Hol}(\gamma) := \exp\!\left( \frac{i}{\hbar}\, \delta S[\gamma] \right). \tag{2.3}$$

By Stokes' theorem, for any surface $\Sigma$ with $\partial\Sigma = \gamma$ one has

$$\delta S[\gamma] = \int_{\Sigma} d\Lambda = \int_{\Sigma} \bigl( dp \wedge dq - dH \wedge dt \bigr). \tag{2.4}$$

For loops at fixed time ($dt = 0$), this reduces to the spatial symplectic flux $\int_{\Sigma} \omega$ with $\omega = dp \wedge dq$.

**Remark 2.1** (*Dimensional Consistency*)**.** The one-form $\Lambda$ has units of action, hence $\delta S[\gamma]$ has units of action and $\delta S[\gamma]/\hbar$ is dimensionless, as required for a holonomy phase and for any subsequent counting interpretation.

**Remark 2.2** (*Noether Current vs. Action One-Form*)**.** The Noether current associated with global phase symmetry has units of number or mass flux and is conserved, but its integrated flux corresponds to particle number or momentum rather than action. The relevant object for the coherence threshold is the action one-form $\Lambda$ and its curvature $d\Lambda$, which encode the holonomy of the phase connection.

*Supports (formal definition).* A *support* is an equivalence class of pairs $(|\psi\rangle, \gamma)$ consisting of a normalized state $|\psi\rangle \in \mathcal{H}$ and an admissible closed loop $\gamma$ in extended phase space for which the prequantum holonomy (2.3) is well-defined. We restrict attention to loops within a fixed deformation (or homology) class such that the holonomy is invariant under smooth deformations of $\gamma$ and under gauge transformations of the prequantum connection, up to the standard $2\pi$ phase ambiguity.

Two pairs $(|\psi\rangle, \gamma)$ and $(|\psi\rangle', \gamma')$ are equivalent if they are related by a gauge transformation and a smooth deformation preserving the holonomy class. A *minimal support* is a support realizing the minimal nontrivial holonomy class in the chosen normalization of $\delta S$.

**Remark 2.3** (*On Conventions and Integrality*)**.** In geometric quantization the existence of a prequantum line bundle requires the standard integrality condition

$$\frac{1}{2\pi\hbar}\int_{\Sigma}\omega\in\mathbb{Z}$$

for relevant closed surfaces $\Sigma$ (equivalently, the prequantum holonomy around admissible loops is well-defined). Throughout we fix the holonomy normalization via the phase factor $\exp(i\,\delta S[\gamma]/\hbar)$. In what follows, the phrase “one quantum of action” refers to a fixed reference scale set by this holonomy normalization, rather than a claim that the minimal nontrivial loop must satisfy $\delta S = \hbar$ in an absolute sense. Equivalently, one may regard the minimal distinguishability scale as a convention-dependent threshold $S_*$ (of order $\hbar$) tied to the chosen holonomy normalization. In the main text we work with the simplest choice $S_* = \hbar$ as a bookkeeping convention for counting “action quanta”. This convention is compatible with the standard integrality condition $(2\pi\hbar)^{-1}\int_{\Sigma}\omega \in \mathbb{Z}$ and only fixes the unit in which action cost is counted. Different semiclassical conventions correspond to different normalizations of the minimal nontrivial holonomy; this does not change the underlying integrality condition.

*Capacity measure.* For a finite family of pure states within a single context, we define the capacity measure as the dimension of their linear span,

$$\mu_{\Omega}(\{|\psi_i\rangle\}) := \dim \operatorname{span}\{|\psi_i\rangle\}. \tag{2.5}$$

For a mixed state with density matrix $\rho$, we define

$$\mu_{\Omega}(\rho) := \exp\!\big(S_{\mathrm{vN}}(\rho)\big), \qquad S_{\mathrm{vN}}(\rho) := -\mathrm{Tr}(\rho \ln \rho), \tag{2.6}$$

where the entropy is measured in natural units (nats). This definition agrees with the pure-state case: for a pure state, $S_{\mathrm{vN}}(\rho) = 0$ and hence $\mu_{\Omega}(\rho) = 1$. Moreover, $\mu_{\Omega}$ is multiplicative on tensor products, and for the maximally mixed state on a $d$-dimensional space one has $S_{\mathrm{vN}} = \ln d$ and thus $\mu_{\Omega} = d$. Accordingly, $\mu_{\Omega}$ admits the interpretation of an *effective number of distinguishable states*.

*Context.* A *context* is a projective measurement (PVM), equivalently a maximal commuting set of observables on $\mathcal{H}$ whose joint spectral projectors define mutually orthogonal outcome-subspaces. Within a single context, we consider finite families of mutually orthogonal pure states (or orthogonal subspaces), for which the pure-state capacity measure (2.5) is additive. Across incompatible contexts (no common CSCO), the relevant subspaces generally overlap, and the pure-state capacity becomes subadditive via the dimension formula for sums of subspaces.

*Example (qubit: $X$ vs. $Z$).* Let $U$ be the eigenstates of the Pauli $X$ operator and $V$ those of the Pauli $Z$ operator. Then $\mu_{\Omega}(U) = \mu_{\Omega}(V) = 2$, while both sets span the full two-dimensional Hilbert space, hence $\mu_{\Omega}(U \cup V) = 2 < 4 = \mu_{\Omega}(U) + \mu_{\Omega}(V)$, witnessing strict subadditivity across incompatible contexts.

**Definition 2.1** (*Capacity (Distinguishability) Measure*)**.** For a finite family of pure states within a context, the capacity measure is defined as the dimension of their span. For a mixed state with density matrix $\rho$, the capacity measure is defined as $\mu_{\Omega}(\rho) := \exp(S_{\mathrm{vN}}(\rho))$, where $S_{\mathrm{vN}}(\rho) = -\mathrm{Tr}(\rho \ln \rho)$.

**Proposition 2.1** (*Bipartite Multiplicative Bound*)**.** *Let $\rho_{AB}$ be a bipartite state on $\mathcal{H}_A \otimes \mathcal{H}_B$ and define $\mu_{\Omega}(\rho) := \exp(S_{\mathrm{vN}}(\rho))$. Then*

$$\mu_{\Omega}(\rho_{AB}) \leq \mu_{\Omega}(\rho_A)\,\mu_{\Omega}(\rho_B),$$

*with equality if and only if $\rho_{AB} = \rho_A \otimes \rho_B$ (equivalently, $I(A{:}B) = 0$).*

**Remark 2.4** (*Contexts vs. Subsystems*)**.** Proposition 2.1 concerns composite systems with tensor-product structure. For two incompatible measurement contexts on a *single* system there is no canonical “joint state” $\rho_{UV}$, so mutual-information factorization criteria do not apply directly. The contextual (pure-state) case is treated separately in Theorem 3.2(a).

*Action budget as a bound on distinguishability.* The curvature $d\Lambda$ represents symplectic flux in extended phase space, and the coherence threshold motivates associating a nontrivial holonomy class with a physically realizable distinguishable alternative. Accordingly, a finite total action budget bounds the number of distinguishable supports that can be coherently sustained, motivating $\mu_{\Omega}$ as an operational proxy for effective distinguishability. This bridge from action to information underlies additivity within a context and the strict subadditivity across incompatible contexts established in Section 3.

Together, these definitions provide a self-contained and dimensionally consistent foundation for the framework.

## 3. Main results: Contextuality from the action budget

### 3.1. Theorem 1: Information bound from the action budget

**Theorem 3.1** (*Information Bound*)**.** *Let $R$ be a finite region of spacetime and let $\{(|\psi_i\rangle, \gamma_i)\}_{i=1}^{N}$ be a family of supports contained in $R$ whose underlying states (or associated outcome-subspaces) are mutually orthogonal in $\mathcal{H}$.*

***Assumption (A)*** (*Information Bound*)**.** The supports admit representatives whose associated flux-carrying regions in extended phase space can be chosen disjoint; equivalently, there exist admissible capping surfaces $\Sigma_i \subset R$ with $\partial\Sigma_i = \gamma_i$ such that the $\Sigma_i$ are pairwise disjoint. *Assumption* (A) is an idealized “disjoint-support” condition that yields a sharp integer bound. When supports cannot be represented by disjoint flux-carrying regions, the same argument motivates a weaker bound in terms of an overlap-controlled action-budget functional (cf. *Remark* 3.2); we do not pursue this generalization here.

*Define the total available action in $R$ by*

$$S_{\mathrm{tot}}(R) := \int_{\Sigma_R} d\Lambda, \tag{3.1}$$

*for an admissible surface $\Sigma_R \subset R$ chosen as part of the bookkeeping definition and required only to contain $\bigcup_i \Sigma_i$ as a disjoint subcollection. (The bound below holds for any such choice of $\Sigma_R$; if desired, one may interpret $S_{\mathrm{tot}}(R)$ as the supremum over admissible choices to obtain a surface-independent budget.) Then the maximal number of distinguishable supports realizable in $R$ satisfies*

$$N \leq \left\lfloor \frac{S_{\mathrm{tot}}(R)}{\hbar} \right\rfloor. \tag{3.2}$$

**Proof.** By Assumption (A) and additivity of integration over disjoint unions,

$$S_{\mathrm{tot}}(R) = \int_{\Sigma_R} d\Lambda \geq \sum_{i=1}^{N} \int_{\Sigma_i} d\Lambda = \sum_{i=1}^{N} \delta S[\gamma_i].$$

By the coherence threshold, each support corresponds to a nontrivial holonomy class and, in the chosen normalization, satisfies $\delta S[\gamma_i] \geq \hbar$. Hence $S_{\mathrm{tot}}(R) \geq N\hbar$, which yields (3.2). $\square$

**Remark 3.1** (*Dimensional Analysis*)**.** Both $S_{\mathrm{tot}}(R)$ and $\hbar$ have the physical dimension of action, so their ratio is dimensionless and the bound (3.2) is well-defined.

**Remark 3.2** (*On Overlaps*)**.** If disjoint representatives cannot be guaranteed, the same reasoning yields an upper bound once the additivity step is replaced by an appropriate action-budget functional on $R$ that controls $\sum_i \delta S[\gamma_i]$ under overlaps. In this work we adopt Assumption (A) to obtain the sharp integer bound (3.2).

*Physical interpretation.* Action quanta serve as a fundamental unit of distinguishability: each distinct support costs at least one quantum of action in the holonomy normalization fixed in Section 2. A finite action budget therefore limits the number of distinguishable alternatives that can be coherently sustained in a given region.

### 3.2. Theorem 2: Contextuality as subadditivity of the capacity measure

**Theorem 3.2** (*Contextuality*)**.** *The capacity measure $\mu_\Omega$, defined in Section 2 (see Definition 2.1 and Proposition 2.1), satisfies:*

1. ***Local additivity (single context).*** *For finite families of pure states (or outcome-subspaces) that are mutually orthogonal within one context, the capacity measure of the union equals the sum of the individual measures.*
2. ***Global subadditivity.***

   (a) ***Pure-state contextual subadditivity.*** *For finite families of pure states belonging to incompatible contexts (no common CSCO), let $\mathcal{H}_U$ and $\mathcal{H}_V$ denote the subspaces they span. Then*

   $$\begin{aligned} \mu_\Omega(U \cup V) &= \dim(\mathcal{H}_U + \mathcal{H}_V) \leq \dim(\mathcal{H}_U) + \dim(\mathcal{H}_V) \\ &= \mu_\Omega(U) + \mu_\Omega(V), \end{aligned}$$

   *with strict inequality whenever $\mathcal{H}_U \cap \mathcal{H}_V \neq \{0\}$, and with equality if and only if $\mathcal{H}_U \cap \mathcal{H}_V = \{0\}$.*

   (b) ***Composite mixed states.*** *For a bipartite state $\rho_{AB}$, subadditivity of von Neumann entropy [14] implies*

   $$S_{\mathrm{vN}}(\rho_{AB}) \leq S_{\mathrm{vN}}(\rho_A) + S_{\mathrm{vN}}(\rho_B),$$

   *hence $\mu_\Omega(\rho_{AB}) \leq \mu_\Omega(\rho_A)\,\mu_\Omega(\rho_B)$, with equality if and only if $\rho_{AB} = \rho_A \otimes \rho_B$ (see also Proposition 2.1). Extending the mixed-state capacity discussion to incompatible measurement contexts on a single system requires an explicit measurement-channel formalism and is left for future work.*

**Proof Sketch** (*1*)**.** Within a single context, orthogonality implies that the span of the union is a direct sum of the individual spans, hence dimensions (and thus $\mu_\Omega$) add.

(2a) For incompatible contexts, the spanned subspaces generally overlap, and the claim follows from the dimension formula $\dim(U+V) = \dim U + \dim V - \dim(U \cap V)$.

(2b) Exponentiating the entropy inequality yields the multiplicative bound; equality holds if and only if the joint state factorizes. $\square$

*Example.* The qubit case ($X$ vs. $Z$) in Section 2 gives $\mu_\Omega(U) = \mu_\Omega(V) = 2$ while $\mu_\Omega(U \cup V) = 2 < 4$.

*Physical interpretation.* Within a single measurement setting, distinctions correspond to orthogonal outcome-subspaces and add at the level of effective dimension. Across incompatible contexts, overlapping subspaces prevent simultaneously realizing all distinctions in a single linear structure, yielding strict subadditivity. In this sense, contextuality appears as an informational signature of constrained distinguishability, consistent with the finite action budget principle.

## 4. Discussion

### 4.1. From topology to contextuality

We have developed a structural chain linking the topology of phase-space holonomy to contextuality via an information-capacity constraint. The starting point is the coherence threshold introduced in Section 2.1: physically distinguishable alternatives are represented by supports whose associated holonomy is nontrivial, so that each distinguishable alternative carries a minimal action cost (reported in units set by $\hbar$ under the holonomy normalization fixed in Section 2). A finite action budget in a spacetime region therefore bounds the number of distinguishable supports (Theorem 3.1), yielding a quantitative limitation on effective distinguishability.

From this standpoint, contextuality can be interpreted as a structural limitation on simultaneously allocating distinguishability across incompatible measurement contexts. Incompatibility of non-commuting observables is reflected, at the level of effective state counting, by the subadditivity of the capacity measure across overlapping subspaces. As shown in Section 3, this subadditivity provides a structural route to contextuality: within a single context the capacity is additive for orthogonal outcome-subspaces, whereas across incompatible contexts the overlap of spanned subspaces forces strict subadditivity (Theorem 3.2).

### 4.2. Comparison with the non-additive measure approach

Our framework has a close conceptual parallel with the information-theoretic approach of Carcassi and Aidala [13], who argue that quantum mechanics requires a non-additive state quantifier and identify non-additivity as the operational root of contextuality. Starting from the statistical–mechanical link between entropy and state counting, they define an entropy-based measure (via the von Neumann entropy) and show that it fails to be additive for non-orthogonal states [13]. In the mixed-state regime, their construction is formally aligned with our definition $\mu_\Omega(\rho) = \exp(S_{\mathrm{vN}}(\rho))$.

The key distinction is the direction of explanation. Carcassi and Aidala proceed *from* an information-theoretic measure and analyze its structural consequences. Here, the informational constraints are motivated *by* a physical coherence threshold: a universal action cost for distinguishability, implemented through phase-space holonomy. In this sense, the non-additivity of effective state counting is not merely a property of an adopted measure, but is tied to a bounded distinguishability resource expressed in action units. Table 1 summarizes the contrast.

Both approaches converge on the non-additive character of quantum state quantification. In the present formulation, this non-additivity is interpreted as the informational signature of a constrained distinguishability resource, expressed as a bounded availability of action quanta.

### 4.3. Experimental signatures and testable predictions

The framework is primarily structural, but it connects naturally with measurable quantities in contemporary platforms. The estimates below are order-of-magnitude translations of the action–capacity viewpoint into experimentally reported regimes.

*Quantum Hall systems.* In the integer quantum Hall effect, the quantized Hall conductance is

$$\sigma_H = \nu \frac{e^2}{h}, \tag{4.1}$$

where $\nu$ is an integer (Chern number) and $h = 2\pi\hbar$. The flux quantum is

$$\Phi_0 = \frac{h}{e} = \frac{2\pi\hbar}{e} \approx 4.14 \times 10^{-15}\,\mathrm{Wb}. \tag{4.2}$$

For a sample of area $A$ in magnetic field $B$, the number of flux quanta is

$$N_\Phi = \frac{BA}{\Phi_0}. \tag{4.3}$$

For $B = 10\,\mathrm{T}$ and $A = 1\,\mathrm{\mu m}^2$, one has $BA = 10^{-11}\,\mathrm{Wb}$ and hence

$$N_\Phi \sim \frac{10^{-11}}{4.14 \times 10^{-15}} \approx 2.4 \times 10^3.$$

The lowest-Landau-level degeneracy $N_\Phi$ provides a concrete example of a finite-dimensional capacity set by flux quanta, consistent with the perspective that effective distinguishability is bounded by available quantized geometric resources.

**Table 1**
Comparison of the Carcassi & Aidala approach and this framework.

| Aspect | Carcassi & Aidala | This framework |
| --- | --- | --- |
| Starting point | Information-theoretic: entropy–state-counting link in statistical mechanics | Physical: coherence threshold as an action cost for distinguishability |
| Measure definition | Measure defined *from* $S_{\mathrm{vN}}$ | Capacity measure motivated *by* an action-budget bound on distinguishability |
| Role of $\hbar$ | Implicit in quantum formalism underlying $S_{\mathrm{vN}}$ | Explicit: sets the holonomy/action normalization and the scale of distinguishability |
| Main emphasis | Non-additivity as a structural necessity for quantum theory | Contextuality derived as subadditivity induced by constrained distinguishability |

*Trapped-ion systems.* State-independent contextuality tests have been realized in trapped-ion systems [15]. In typical platforms, coherence times can reach the millisecond regime while gate times are on the order of microseconds, suggesting an operational ratio

$$N_{\mathrm{ops}} \sim \frac{t_{\mathrm{coh}}}{t_{\mathrm{gate}}} \sim 10^3. \tag{4.4}$$

This ratio is not itself a direct measurement of action, but it provides a practical proxy for the depth of coherent distinguishable operations available before decoherence dominates. Contextuality inequalities (e.g. Klyachko-type tests [4]) operationally probe incompatibility across contexts and are compatible with the subadditivity viewpoint encoded in Theorem 3.2.

*Photonic systems.* Topological photonics experiments have observed quantization of geometric phase and robust transport in protected settings [10]. In regimes where a controlled parametric cycle admits an effective action scale $S$ (dimension $\mathrm{ML}^2\ \mathrm{T}^{-1}$), the action–capacity viewpoint suggests an associated bound of the form $N \sim S/\hbar$ for the number of distinguishable phase-coherent alternatives supported by the cycle.

*Proposed experimental protocols.* The framework suggests several concrete tests:

1. **Capacity tomography (mixed states).** Estimate $S_{\mathrm{vN}}(\rho)$ via state tomography and compare $\mu_\Omega(\rho) = \exp(S_{\mathrm{vN}}(\rho))$ against the multiplicative bound of Proposition 2.1 for composite systems.
2. **Contextuality witness (pure states).** Construct families of states drawn from incompatible contexts and verify strict subadditivity of the span dimension, as in Theorem 3.2(a), using dimension-based witnesses.
3. **Action-limited computation.** In platforms with tunable coherence properties (e.g. superconducting circuits), test whether achievable coherent circuit depth correlates with a dimensionless action-like budget (e.g. $\omega T_2$).

### 4.4. Coherence and quantum correlations in realistic systems

The capacity measure $\mu_\Omega$ connects naturally to operational notions of coherence and correlation used in quantum information. In resource-theoretic terms, coherence characterizes basis-dependent superposition relative to a chosen reference basis, while correlation measures quantify nonclassical dependencies between subsystems and/or measurement choices. In realistic platforms, these resources are generated and probed under open-system conditions, where driving, dissipation, and dephasing constrain the accessible nonclassical features.

For example, Obada and Mohamed analyze two non-interacting trapped ions in spatially separated cavities in the presence of intrinsic decoherence, tracking several correlation witnesses (including Bell-type indicators, geometric quantum discord, measurement-induced nonlocality, and entanglement measures) and their degradation under decoherence [16]. Related bipartite scenarios, such as a double-quantum-dot excitonic system, have been used to study non-local correlations and their dependence on system parameters and environmental effects [17]. Beyond entanglement, Mohamed et al. employ skew-information based quantifiers together with Bell-type witnesses to diagnose nonclassical correlations in a two-qubit Heisenberg XYZ model under phase damping [18]. Taken together, these studies support treating coherence and correlation resources as experimentally constrained, which aligns with interpreting $\mu_\Omega$ as a coarse-grained proxy for the effective number of distinguishable alternatives sustainable in a given physical regime.

*Quantum coherence.* Operational measures of coherence (e.g. relative-entropy and norm-based quantifiers) characterize how superposition structure degrades under noise. Our capacity measure provides a complementary, coarse-grained notion: it quantifies an effective number of distinguishable alternatives sustained by a given state (pure-state span dimension) or ensemble (mixed-state $\exp(S_{\mathrm{vN}})$). Under decoherence channels, $S_{\mathrm{vN}}$ typically increases and the accessible coherent structure in a chosen basis typically degrades; correspondingly, the operationally available distinguishability resources shrink, in line with the action-budget interpretation.

*Quantum correlations beyond entanglement.* Quantum correlations encompass entanglement as well as more general nonclassical correlations (e.g. discord-like effects) that arise from non-commutativity and incompatibility of observables. In the present framework, correlations manifest as non-factorization of the joint state, yielding strict inequality in Proposition 2.1 (mixed states), while incompatibility of contexts manifests as strict subadditivity of span-based capacity (pure states) as in Theorem 3.2(a). These inequalities provide a unified way to express the fact that the effective number of jointly realizable distinctions is smaller than what naive additivity would predict.

*Experimental realizations.* State-independent contextuality tests have also been realized in photonic and qutrit platforms [19], providing operational witnesses of incompatibility across contexts. Within our viewpoint, such witnesses are naturally interpreted as signatures of strict subadditivity: not all distinctions associated with incompatible measurement structures can be simultaneously represented as independent orthogonal alternatives.

### 4.5. Experimental scales and action budget

We provide order-of-magnitude estimates illustrating how the capacity bound can be related to experimentally reported coherence parameters.

In superconducting transmon devices, near-millisecond coherence has been reported: Tuokkola et al. [20] measure relaxation and echo dephasing times in the sub-millisecond regime, and Bland et al. [21] report millisecond-scale lifetimes in a 2D transmon architecture, with $T_1$ reaching up to $1.68\,\mathrm{ms}$. Taking a representative qubit frequency $\omega/(2\pi) \sim 5\,\mathrm{GHz}$, a conservative coherence window $T_2 \sim 10^{-4}$–$10^{-3}$ s yields a dimensionless scale

$$\omega T_2 \sim 10^6\text{–}10^7, \tag{4.5}$$

suggesting that many action quanta (in units set by $\hbar$ under the chosen normalization) may be available before decoherence dominates. Within the present framework, such scales provide intuition for why large effective distinguishability capacities can be sustained in current devices and how Theorem 3.1 should be interpreted operationally.

For trapped-ion platforms, typical coherence times and gate times reported in reviews such as [22] yield operational ratios $N_{\mathrm{ops}} \sim t_{\mathrm{coh}}/t_{\mathrm{gate}} \sim 10^3$. These estimates are illustrative; targeted experimental tests of the action–capacity relation remain for future work.

### *4.6. Relation to contemporary approaches*

Our formulation fits naturally into programs that interpret quantum theory in terms of information and resource constraints. Operational and resource-theoretic perspectives on contextuality [5,11,12] characterize contextuality as a limitation on admissible operational models and as a resource for quantum advantage. Here, this limitation is tied to a structural coherence requirement: distinguishability is constrained by a bounded action budget expressed through phase-space holonomy.

This perspective also resonates with condensed-matter mechanisms where local constraints restrict accessible configurations. For example, rigid “ice-rule” constraints can reduce effective Hilbert space and support emergent gauge structure; a microscopic construction along these lines is given by Han and Kivelson [23]. In their setting, local constraints restrict admissible configurations and induce emergent gauge dynamics; in ours, the coherence threshold restricts the number of distinguishable supports and yields contextuality via subadditivity. In both cases, what appears as a fundamental structure can be viewed as arising from deeper consistency constraints.

### *4.7. Limitations and outlook*

Several limitations should be emphasized. First, the coherence threshold is adopted as a structural principle; clarifying its deeper origin (e.g. in terms of explicit topological charges or microscopic mechanisms) remains an important open direction. Second, the assumption of disjoint representatives in Theorem 3.1 is a technical hypothesis that yields a sharp integer bound; relaxing it requires a more general action-budget functional that controls overlaps (Remark 3.2).

Regarding capacity subadditivity, the pure-state result follows from elementary linear-algebraic structure (Theorem 3.2(a)), while the mixed-state multiplicative bound is anchored in standard entropy inequalities (Proposition 2.1 and [14]). Extending the mixed-state contextual discussion for incompatible measurement contexts on a single system to a fully general measurement-channel formalism is left for future work.

Future directions include:

- developing a fully general mixed-state contextual capacity framework for incompatible contexts via explicit measurement channels;
- identifying condensed-matter or engineered platforms where the action–cost principle can be tested quantitatively;
- exploring possible links between finite distinguishability resources and gravitational/coherence constraints at microscopic scales;
- investigating implications of the capacity measure for computational complexity and contextuality-based resource theories.

Overall, the framework suggests that quantization of action can be viewed not only as a postulate, but also as a structural feature that constrains distinguishability and thereby underpins non-additive effective state counting and contextuality.

## 5. Conclusion

We have argued that quantum contextuality need not be treated solely as an independent axiom of quantum theory, but can be interpreted as a consequence of a single structural coherence principle. As a working assumption, we adopt a *coherence threshold*: the action increment accumulated around an admissible closed loop in extended phase space must correspond to a nontrivial prequantum holonomy class, with the scale fixed by the reduced Planck constant (Section 2.1). This assumption is motivated by the requirement of global phase consistency in geometric quantization and is used here to derive information-theoretic constraints.

From the coherence threshold we obtain an action–capacity bound (Theorem 3.1): a finite action budget available in an admissible region limits the number of distinguishable supports that can be coherently sustained. On the informational side, this motivates the capacity measure $\mu_\Omega$, defined as the span dimension for finite pure-state families and as an entropy-exponential effective dimension for mixed states (Definition 2.1). We showed that $\mu_\Omega$ is additive within a single measurement context (orthogonal outcome-subspaces), while across incompatible contexts it becomes subadditive due to overlap of the spanned subspaces (Theorem 3.2(a)), yielding a subadditivity-based capacity signature of contextuality (incompatibility) as a manifestation of constrained distinguishability. For composite mixed states, the corresponding multiplicative bound follows from standard entropy inequalities (Proposition 2.1 and [14]), indicating robustness beyond the pure-state regime, while a fully general mixed-state contextual formulation for incompatible contexts on a single system remains to be developed.

The logical chain can be summarized succinctly: a coherence threshold constrains distinguishability, which constrains effective information capacity, and this constraint is expressed operationally as contextual subadditivity.

In this perspective, the reduced Planck constant functions not only as a dimensional constant, but as the structural scale that fixes the holonomy normalization underlying physical distinguishability within the proposed framework. Accordingly, contextuality can be placed on the same structural footing as other quantization phenomena, insofar as all reflect consistency constraints on globally coherent phase structure.

Finally, we connected the framework to experimentally accessible regimes in quantum Hall systems, trapped-ion platforms, and topological photonics (Section 4.3), and related $\mu_\Omega$ to operational notions of coherence and correlation in realistic systems. These connections are currently order-of-magnitude and provide operational proxies rather than direct measurements of the Poincaré–Cartan action. They suggest concrete avenues for testing and extending the action–capacity viewpoint in contemporary quantum hardware and condensed-matter settings.

## CRediT authorship contribution statement

**Maksym Altunin:** Writing – review & editing, Writing – original draft, Methodology, Formal analysis, Conceptualization.

## Declaration of Generative AI and AI-assisted technologies in the writing process

During the preparation of this work, the author used ChatGPT (OpenAI) to improve language and readability and to help restructure the presentation. After using this tool, the author reviewed and edited the content as needed and takes full responsibility for the content of the published article.

## Funding

This research received no specific grant from any funding agency in the public, commercial, or not-for-profit sectors. The author is an independent researcher.

## Declaration of competing interest

The author declares no known competing financial interests or personal relationships that could have appeared to influence the work reported in this paper.

## Appendix A. Proof of contextual subadditivity

### *A.1. Pure-state case*

For a finite family of pure states, the capacity measure is defined as the dimension of their linear span, equivalently the rank of the projector onto that span. Given two finite families $U$ and $V$ of pure states, let

$$\mathcal{H}_U := \mathrm{span}(U), \qquad \mathcal{H}_V := \mathrm{span}(V).$$

By definition,

$$\begin{aligned} \mu_\Omega(U) = \dim(\mathcal{H}_U), \qquad \mu_\Omega(V) = \dim(\mathcal{H}_V), \\ \mu_\Omega(U \cup V) = \dim(\mathcal{H}_U + \mathcal{H}_V). \end{aligned}$$

The standard dimension formula for sums of subspaces yields

$$\dim(\mathcal{H}_U + \mathcal{H}_V) = \dim(\mathcal{H}_U) + \dim(\mathcal{H}_V) - \dim(\mathcal{H}_U \cap \mathcal{H}_V). \tag{A.1}$$

Substituting into the definition of $\mu_\Omega$ gives

$$\mu_\Omega(U \cup V) = \mu_\Omega(U) + \mu_\Omega(V) - \dim(\mathcal{H}_U \cap \mathcal{H}_V) \leq \mu_\Omega(U) + \mu_\Omega(V), \tag{A.2}$$

with equality if and only if $\mathcal{H}_U \cap \mathcal{H}_V = \{0\}$.

*Local additivity (single context).* Within a single measurement context (a PVM/maximal commuting set), distinct outcomes correspond to mutually orthogonal subspaces. For families $U$ and $V$ drawn from such orthogonal outcome-subspaces, one has $\mathcal{H}_U \perp \mathcal{H}_V$, hence $\mathcal{H}_U \cap \mathcal{H}_V = \{0\}$ and (A.2) reduces to additivity:

$$\mu_\Omega(U \cup V) = \mu_\Omega(U) + \mu_\Omega(V).$$

*Incompatible contexts (strict subadditivity).* For families drawn from incompatible contexts, the spanned subspaces $\mathcal{H}_U$ and $\mathcal{H}_V$ generally overlap. Whenever $\mathcal{H}_U \cap \mathcal{H}_V \neq \{0\}$, (A.2) yields strict subadditivity:

$$\mu_\Omega(U \cup V) < \mu_\Omega(U) + \mu_\Omega(V).$$

(If $\mathcal{H}_U \cap \mathcal{H}_V = \{0\}$, then additivity holds even if the underlying observables defining the two families do not commute.) This establishes Theorem 3.2(a).

### *A.2. Mixed-state case*

For a mixed state $\rho$, the capacity measure is defined by

$$\mu_\Omega(\rho) := \exp(S_{\mathrm{vN}}(\rho)), \qquad S_{\mathrm{vN}}(\rho) := -\mathrm{Tr}(\rho \ln \rho).$$

For a bipartite state $\rho_{AB}$, subadditivity of von Neumann entropy [14] states that

$$S_{\mathrm{vN}}(\rho_{AB}) \leq S_{\mathrm{vN}}(\rho_A) + S_{\mathrm{vN}}(\rho_B). \tag{A.3}$$

Exponentiating (A.3) yields the multiplicative bound

$$\mu_\Omega(\rho_{AB}) \leq \mu_\Omega(\rho_A)\, \mu_\Omega(\rho_B).$$

Moreover, equality holds if and only if $\rho_{AB} = \rho_A \otimes \rho_B$, equivalently the mutual information $I(A:B) = 0$; for correlated states one has strict inequality. This is precisely the statement used in Theorem 3.2(b) and recorded in Proposition 2.1.

Taken together, the pure-state identity (A.2) (linear subadditivity via subspace overlap) and the mixed-state inequality (A.3) (multiplicative subadditivity via entropy) complete the proof of contextual subadditivity in the regimes treated in the main text.

## Data availability

No data was used for the research described in the article.